\documentclass[
aps,
pra,
twocolumn,
superscriptaddress,
longbibliography,
amsmath,
amssymb
]{revtex4-2}

\usepackage[T1]{fontenc}
\usepackage[utf8]{inputenc}

\usepackage{graphicx}
\usepackage{booktabs}
\usepackage{multirow}
\usepackage{array}
\usepackage{tabularx}

\usepackage{amsmath}
\usepackage{amssymb}
\usepackage{mathtools}
\usepackage{bm}

\usepackage{siunitx}

\usepackage{physics}      
\usepackage{braket}       

\usepackage{xcolor}

\usepackage{float}
\usepackage{placeins}

\usepackage[
colorlinks=true,
linkcolor=blue,
citecolor=blue,
urlcolor=blue
]{hyperref}

\begin{document}

\title{Physics-Guided Machine Learning of PPT/NPT Structure in Graph-Derived Two-Qutrit States}

\author{Aryan Garg, Rohit Kumar*, Deshraj Meena*, Anurag Chauhan*}
\affiliation{Delhi Technological University, Delhi, 110042, India}

%

\begin{abstract}

Quantum states constructed from graphs have recently emerged as a useful tool in quantum information theory. In this study, we explore the $A_{\alpha}$-graph construction, which assigns a one-parameter family of states to every weighted/unweighted graph, and ask whether its structure allows us to classify PPT/NPT character from a reduced number of observables. Because the states in this family are real by construction, only 44 of the 80 Gell-Mann observables are nonzero, and because each graph has a single threshold in $\alpha$ separating PPT from NPT states, exact labels are easy to generate. A neural network trained on $1.5 \times 10^{6}$ states separates PPT from NPT with 95.7\% accuracy on graphs it has not seen during training. We use mutual information (MI) and SHAP analysis to investigate the individual contribution of each observable and construct reduced feature sets of 36 and 32 observables, finding that they retain 94.9\% and 93.4\% accuracy, respectively. We then test the models on PPT-entangled states that were completely absent from the training along with a set of separable states constructed from two separability conditions we derive. Almost all of the PPT-entangled states are classified as NPT while most of the matched separable states are classified as PPT. We present this as an observation rather than as evidence that such classifiers learn entanglement in general.

\end{abstract}

\maketitle

\section{Introduction}
\label{sec:introduction}

Entanglement is a key resource in quantum information processing~\cite{horodecki2009}, yet determining whether a given mixed quantum state is entangled remains a challenging problem~\cite{gurvits2004}. For bipartite systems of two qubits ($2\otimes2$) and of a qubit and a qutrit ($2\otimes3$), the Peres--Horodecki positive partial transpose (PPT) criterion~\cite{peres1996} is necessary and sufficient for separability~\cite{horodecki1996}. In higher dimensions it is only necessary, because entangled states with a positive partial transpose (PPT-entangled states) exist~\cite{horodecki1997,bennett1999} and cannot be identified by the PPT criterion alone~\cite{horodecki1998}. Other criteria~\cite{guhne2009}, including the computable cross-norm or realignment (CCNR) criterion~\cite{chenwu2003,rudolph2005} and extensions of it~\cite{zhang2008}, can detect some of these states, but they too are sufficient rather than necessary. The two-qutrit ($3\otimes3$) system is the smallest bipartite system with equal local dimensions in which this distinction arises and offers a much richer setting for studying entanglement~\cite{erhard2020}.

Full quantum state tomography becomes increasingly demanding as the local dimension $d$ increases~\cite{thew2002}. A general $d\otimes d$ bipartite state requires estimating $d^4-1$ independent real parameters, corresponding to $80$, $255$, and $624$ parameters for $d=3$, $4$, and $5$, respectively. Applying the PPT criterion additionally requires computing the eigenvalues of the partially transposed density matrix, with the computational cost of eigenvalue computation increasing with dimension. These considerations motivate the need for alternative approaches to entanglement detection that do not require complete state reconstruction. Machine-learning methods offer one such possibility by learning the relationship between a set of measurable observables and the entanglement properties of a quantum state~\cite{carleo2019}. Previous studies have demonstrated the feasibility of this approach~\cite{gao2018,roik2021} using partial measurement information~\cite{ma_yung2018,koutny2023} and reduced feature representations~\cite{asif2023} for different classes of quantum states~\cite{lu2018}. However, the predictive performance of such classifiers must be interpreted in the context of their training labels. In particular, a classifier trained to distinguish PPT from NPT states learns to reproduce the PPT boundary, and high accuracy on held-out states does not by itself establish whether it responds to entanglement more generally or primarily to the position of a state relative to that boundary. PPT-entangled states, which are labeled PPT despite being entangled, provide a means of investigating this distinction~\cite{goes2021,hiesmayr2021}.

Graph-derived density matrices offer a controlled setting for exploring these questions~\cite{hein2004}. Density matrices built from graph Laplacians~\cite{braunstein2006anncomb,wu2006} admit combinatorial separability~\cite{braunstein2006pra} and PPT conditions~\cite{hildebrand2008}, and the $A_{\alpha}$-graph states construction of Kumar and Adhikari~\cite{kumar2026} extends them to a one-parameter family defined for every weighted/unweighted graph. The $A_{\alpha}$-graph states are attractive for three reasons. First, their PPT/NPT behavior is monotonic in $\alpha$: for a given graph the state is NPT below a single threshold $\alpha_{\star}$ and PPT above it, allowing the approach to the PPT boundary to be controlled at the graph level~\cite{kumar2026}. Second, a graph determines its states mathematically, enabling the generation of large datasets with exact labels. Third, these states are real by construction, so only $44$ of the $80$ Gell-Mann observables are nonzero. This provides an opportunity to investigate whether the structural constraints of graph-derived states can be exploited to achieve entanglement classification using fewer observables than required for complete state reconstruction. To our knowledge, the $A_{\alpha}$ family has not previously been investigated as a testbed for machine-learning-based entanglement classification.

Our central task is to classify $A_{\alpha}$ states of two qutrits as PPT or NPT from Gell-Mann expectation values, using a residual multilayer perceptron (MLP) ensemble and an XGBoost baseline~\cite{chen_guestrin2016}. Around this task we make the following contributions. (i) We construct a graph-level, exactly labeled dataset of $1.5\times10^{6}$ states, and prevent leakage between related states through graph-level splits and training-only standardization and feature ranking~\cite{kapoor_narayanan2023}. (ii) We determine how much of the $44$-observable representation is needed by comparing the correlation-tensor-only representation with subsets selected by mutual information (MI) and SHAP~\cite{lundberg_lee2017}, and investigate why the two selection methods disagree. (iii) We derive two graph-structure-dependent sufficient conditions for separability within the $A_{\alpha}$ family. The first applies to graphs without cross edges, while the second establishes a graph-dependent sufficient threshold for separability in graphs containing cross edges. These conditions provide explicit separability certificates for constructing controlled sets of certified-separable states for independent evaluation. (iv) We use these states to design a diagnostic of what PPT/NPT classifiers respond to. The trained models are evaluated on states satisfying PPT while violating the separability bound of the enhanced CCNR criterion, thereby certifying them as PPT-entangled. These states are absent from the training data and are compared with certified-separable controls matched in minimum partial-transpose eigenvalue. The diagnostic is not used for training or model selection; rather, it examines whether model responses can be explained by proximity to the PPT boundary alone or also reflect differences associated with entanglement.

The paper is organized as follows. Section~\ref{sec:preliminaries} reviews the $A_{\alpha}$ construction, the generalized Bloch representation, and the criteria used for labeling and certification, and presents the separability conditions. Section~\ref{sec:methodology} describes the data generation, models, and evaluation procedure. Section~\ref{sec:results} presents the classification results, feature analysis, and diagnostic on PPT-entangled states. Section~\ref{sec:conclusion} summarizes the findings and their limitations.

\section{Preliminaries}

\label{sec:preliminaries}

This section establishes the theoretical framework for bipartite-qutrit states, the $A_{\alpha}$ graph-state construction, the generalized Bloch representation, and the criteria used to characterize PPT, NPT, and PPT-entangled states. We also define negativity as a continuous measure of NPT entanglement.

\subsection{$A_{\alpha}$ Graph States}

Following the $A_{\alpha}$ graph-state construction, let $G=(V,E)$ be a weighted, undirected graph with nine vertices, symmetric weighted adjacency matrix $A$, and diagonal degree matrix $D=\operatorname{diag}(d_1,\ldots,d_9)$, where $d_i=\sum_j A_{ij}$. We identify the nine vertices with the product basis states $|i\rangle_A\otimes|j\rangle_B$ of $\mathbb{C}^{3}\otimes\mathbb{C}^{3}$, with $i,j\in\{0,1,2\}$, so that the states constructed below describe two qutrits. The $A_{\alpha}$ graph matrix~\cite{nikiforov2017} is
\begin{equation}
A_{\alpha}(G)=\alpha D+(1-\alpha)A,\qquad 0<\alpha\leq1.
\label{eq:a_alpha_matrix}
\end{equation}
Writing the total graph degree as
\begin{equation}
d_G=\operatorname{Tr}(D)=\sum_{i=1}^{9}d_i,
\label{eq:total_degree}
\end{equation}
the associated density operator is~\cite{kumar2026}
\begin{equation}
\rho_{\alpha}(G)=\frac{A_{\alpha}(G)}{\alpha d_G}
=\frac{\alpha D+(1-\alpha)A}{\alpha d_G}.
\label{eq:a_alpha_state}
\end{equation}
For a nonnegative adjacency matrix with zero diagonal, Eq.~(\ref{eq:a_alpha_state}) has unit trace. It defines a physical state whenever $A_{\alpha}(G)\succeq0$. For each graph, the physically admissible values of $\alpha$ form an interval $[\alpha_0,1]$, where
\begin{equation}
\alpha_0=\min\{\alpha:A_{\alpha}(G)\succeq0\}
\label{eq:alpha_zero}
\end{equation}
is the positivity threshold.

\subsection{Generalized Bloch Representation}
\label{sec:bloch_representation}

The observables used as model inputs are expectation values in the generalized Bloch representation~\cite{bertlmann2008}. For a qutrit, the eight Gell-Mann matrices $\{\lambda_i\}_{i=1}^{8}$ form an orthogonal, traceless, Hermitian basis for the traceless single-qutrit operators. In the convention used here, they are
\begin{align}
\lambda_1&=\begin{pmatrix}0&1&0\\1&0&0\\0&0&0\end{pmatrix},
&\lambda_2&=\begin{pmatrix}0&-i&0\\i&0&0\\0&0&0\end{pmatrix},\\[0.5em]
\lambda_3&=\begin{pmatrix}1&0&0\\0&-1&0\\0&0&0\end{pmatrix},
&\lambda_4&=\begin{pmatrix}0&0&1\\0&0&0\\1&0&0\end{pmatrix},\\[0.5em]
\lambda_5&=\begin{pmatrix}0&0&-i\\0&0&0\\i&0&0\end{pmatrix},
&\lambda_6&=\begin{pmatrix}0&0&0\\0&0&1\\0&1&0\end{pmatrix},\\[0.5em]
\lambda_7&=\begin{pmatrix}0&0&0\\0&0&-i\\0&i&0\end{pmatrix},
&\lambda_8&=\frac{1}{\sqrt{3}}\begin{pmatrix}1&0&0\\0&1&0\\0&0&-2\end{pmatrix}.
\label{eq:gell_mann_matrices}
\end{align}
They satisfy
\begin{equation}
\operatorname{Tr}(\lambda_i\lambda_j)=2\delta_{ij}.
\label{eq:gell_mann_orthogonality}
\end{equation}
Together with the identity $I_3$, they give the expansion
\begin{equation}
\begin{aligned}
\rho=\frac{1}{9}\bigg[&I\otimes I+\frac{3}{2}\sum_{i=1}^{8}r_i\lambda_i\otimes I
+\frac{3}{2}\sum_{j=1}^{8}s_jI\otimes\lambda_j\\
&+\frac{9}{4}\sum_{i=1}^{8}\sum_{j=1}^{8}T_{ij}\lambda_i\otimes\lambda_j\bigg],
\end{aligned}
\label{eq:bloch_expansion}
\end{equation}
where the local Bloch components and correlation tensor are
\begin{align}
r_i&=\operatorname{Tr}(\rho\,\lambda_i\otimes I),\label{eq:local_A}\\
s_j&=\operatorname{Tr}(\rho\,I\otimes\lambda_j),\label{eq:local_B}\\
T_{ij}&=\operatorname{Tr}(\rho\,\lambda_i\otimes\lambda_j).\label{eq:correlation_tensor}
\end{align}
The identity--identity coefficient is fixed by normalization and is omitted from the input vector. An arbitrary bipartite-qutrit density matrix therefore yields $8+8+64=80$ real-valued observables in this representation.

\subsection{Peres--Horodecki PPT Criterion}

The partial transpose with respect to subsystem $B$ is defined by
\begin{equation}
\rho^{T_B}=(I\otimes T)\rho,
\label{eq:partial_transpose}
\end{equation}
where $T$ denotes matrix transposition on subsystem $B$ only. A state is said to have positive partial transpose (PPT) if
\begin{equation}
\rho^{T_B}\succeq0,
\label{eq:ppt_condition}
\end{equation}
and is non-positive under partial transpose (NPT) if $\rho^{T_B}$ has at least one negative eigenvalue. Every separable bipartite state is PPT~\cite{peres1996}, consequently, an NPT state is necessarily entangled. In $3\otimes3$ systems, however, PPT is not sufficient for separability: PPT-entangled states can exist~\cite{horodecki1997}.

\subsection{Negativity}
\label{sec:negativity}

The negativity provides a continuous measure of NPT entanglement for a bipartite state $\rho$~\cite{vidalwerner2002}. It is defined by
\begin{equation}
\mathcal{N}(\rho)=\frac{\|\rho^{T_B}\|_1-1}{2},
\label{eq:negativity}
\end{equation}
where $\|X\|_1=\operatorname{Tr}\sqrt{X^{\dagger}X}$ is the trace norm. Equivalently, if $\{\mu_i\}$ are the eigenvalues of $\rho^{T_B}$, then
\begin{equation}
\mathcal{N}(\rho)=\sum_{\mu_i<0}|\mu_i|.
\label{eq:negativity_eigenvalues}
\end{equation}
PPT states have zero negativity, whereas NPT states have positive negativity. Negativity therefore quantifies the magnitude of the negative part of the partial-transpose spectrum, but it does not distinguish separable states from PPT-entangled states.

\subsection{Enhanced CCNR Criterion}
\label{sec:zhang_criterion}

To identify PPT-entangled states for an independent evaluation, we use the enhanced version of the computable cross-norm or realignment (CCNR) criterion~\cite{rudolph2005} of Zhang \emph{et al.}~\cite{zhang2008}. Let $\rho_A=\operatorname{Tr}_B(\rho)$ and $\rho_B=\operatorname{Tr}_A(\rho)$ denote the reduced density operators. The realignment map $\mathcal{R}$~\cite{chenwu2003} rearranges the entries of a bipartite operator according to
\begin{equation}
[\mathcal{R}(X)]_{ik,jl}=X_{ij,kl},
\label{eq:realignment_map}
\end{equation}
where $i,k$ label the subsystem-$A$ indices and $j,l$ label the subsystem-$B$ indices.

\noindent\textbf{Theorem 1 (Zhang \emph{et al.})} If a bipartite density operator $\rho$ is separable, then
\begin{equation}
\left\|\mathcal{R}\!\left(\rho-\rho_A\otimes\rho_B\right)\right\|_1
\leq
\sqrt{\left(1-\operatorname{Tr}(\rho_A^2)\right)
\left(1-\operatorname{Tr}(\rho_B^2)\right)},
\label{eq:zhang_extended_ccnr}
\end{equation}
where $\|X\|_1=\operatorname{Tr}\sqrt{X^{\dagger}X}$ is the trace norm. A violation of Eq.~(\ref{eq:zhang_extended_ccnr}) is therefore a sufficient certificate of entanglement. When a state also satisfies the PPT condition in Eq.~(\ref{eq:ppt_condition}), the two tests jointly certify it as PPT-entangled. 

\subsection{Certified-Separable $A_{\alpha}$ States}
\label{sec:separable_theory}

Since PPT does not imply separability in $3\otimes3$, controlling for the
PPT-entangled test set requires $A_{\alpha}$ states that are provably
separable. The constructions below extend the edge-decomposition approach
used for graph Laplacian states~\cite{braunstein2006anncomb,wu2006} to the
$A_{\alpha}$ family.

We label vertex $x=3i+j$ by the basis state $|i\rangle_A|j\rangle_B$. An edge
$e=\{u,v\}$ with $u=(i,j)$ and $v=(k,l)$ carries a weight $w_e=A_{uv}>0$ and is
called a \emph{row} edge if $i=k$, a \emph{column} edge if $j=l$, and a
\emph{cross} edge otherwise. The graphs used here are connected
(Sec.~\ref{sec:methodology}), so $d_x=\sum_{e\ni x}w_e>0$ for every vertex $x$. For each edge let
$K_e=(|u\rangle+|v\rangle)(\langle u|+\langle v|)$. For a row edge and a column
edge, respectively,
\begin{align}
K_e&=|i\rangle\langle i|\otimes(|j\rangle+|l\rangle)(\langle j|+\langle l|),\\
K_e&=(|i\rangle+|k\rangle)(\langle i|+\langle k|)\otimes|j\rangle\langle j|,
\end{align}
both of which are positive product operators.

Since $\sum_e w_eK_e=D+A$ (the signless Laplacian~\cite{nikiforov2017}) and
$A_\alpha(G)=(1-\alpha)(D+A)+(2\alpha-1)D$, we obtain for every graph
\begin{equation}
\alpha d_G\,\rho_{\alpha}=(1-\alpha)\sum_{e}w_eK_e+(2\alpha-1)\sum_{x}d_x|x\rangle\langle x|.
\label{eq:edge_decomposition}
\end{equation}
For $\alpha\ge1/2$ the second term is a nonnegative combination of the product
projectors $|i\rangle\langle i|\otimes|j\rangle\langle j|$, hence separable. The
two cases below differ in whether the first term is separable.

\subsubsection{Graphs without cross edges}
\label{sec:sep_nocross}

\noindent\textbf{Proposition 1.} If $G$ has no cross edge and $\alpha\geq1/2$,
then $\rho_{\alpha}(G)$ is separable. Moreover $\rho_{\alpha}^{T_B}=\rho_{\alpha}$
for all $\alpha$, so $\alpha_{\star}=\alpha_0$ and every physical state is PPT.

\medskip
\noindent\emph{Proof.} Every $K_e$ is a positive product operator, so for
$\alpha\ge1/2$ Eq.~(\ref{eq:edge_decomposition}) is a nonnegative combination of
positive product operators. Note that the partial transposition operation ($T_B$) maps
$|i,j\rangle\langle k,l|$ to $|i,l\rangle\langle k,j|$ and fixes every diagonal
term. A row edge ($i=k$) has $(|i,j\rangle\langle i,l|)^{T_B}=|i,l\rangle\langle i,j|$,
the conjugate term of the same edge, so $|u\rangle\langle v|+|v\rangle\langle u|$
is mapped to itself, and any column edge ($j=l$) is left unchanged. Hence
$A^{T_B}=A$ and $D^{T_B}=D$, so $\rho_\alpha^{T_B}=\rho_\alpha\succeq0$ on the
whole physical interval, the NPT region is empty, and $\alpha_\star=\alpha_0$.
$\square$

\subsubsection{Graphs with cross edges}
\label{sec:sep_cross}

For a cross edge, $K_e$ is not a product operator. The four basis states
$|ij\rangle,|il\rangle,|kj\rangle,|kl\rangle$ span the subspace
$\mathcal{H}_e=\mathrm{span}\{|i\rangle,|k\rangle\}\otimes\mathrm{span}\{|j\rangle,|l\rangle\}\cong\mathbb{C}^2\otimes\mathbb{C}^2$,
a two-qubit block in which $u=(i,j)$ and $v=(k,l)$ are opposite corners; let
$a_e=(i,l)$ and $b_e=(k,j)$ be the other two (\emph{crossed}) corners. Define
\begin{equation}
\tilde c_x=\sum_{e\ \mathrm{cross}:\ x\in\{a_e,b_e\}}w_e,\qquad
\alpha_{\mathrm{cert}}(G)=\max_{x}\frac{d_x+\tilde c_x}{2d_x+\tilde c_x}.
\label{eq:alpha_cert}
\end{equation}

\noindent\textbf{Proposition 2.} If $\alpha\geq\alpha_{\mathrm{cert}}(G)$, then
$\rho_{\alpha}(G)$ is separable.

\medskip
\noindent\emph{Proof.} For a cross edge $e$ let
$Y_e=K_e+|a_e\rangle\langle a_e|+|b_e\rangle\langle b_e|$. We first show that
$Y_e$ is separable by writing it as an explicit sum of product operators. Let
$\mathrm{i}=\sqrt{-1}$ (not to be confused with the row label $i$) and, for
$m=0,1,2,3$, set $\sigma_m=|i\rangle+\mathrm{i}^{\,m}|k\rangle$ and
$\tau_m=|j\rangle+(-\mathrm{i})^{m}|l\rangle$. Then
$\psi_m=\sigma_m\otimes\tau_m=|u\rangle+(-\mathrm{i})^{m}|a_e\rangle+\mathrm{i}^{\,m}|b_e\rangle+|v\rangle$
and
\begin{equation}
Y_e=\frac14\sum_{m=0}^{3}|\sigma_m\rangle\langle\sigma_m|\otimes|\tau_m\rangle\langle\tau_m|.
\label{eq:Y_product_decomposition}
\end{equation}
Indeed, in $\frac14\sum_m|\psi_m\rangle\langle\psi_m|$ the diagonal entries and
the $u$--$v$ coherence carry phase $1$ and survive, while every other entry
carries a phase $\omega^m$ with $\omega\in\{\mathrm{i},-1,-\mathrm{i}\}$ and sums
to zero over $m=0,\dots,3$. Each term in
Eq.~(\ref{eq:Y_product_decomposition}) is a positive product operator on
$\mathbb{C}^3\otimes\mathbb{C}^3$, since $\sigma_m\in\mathrm{span}\{|i\rangle,|k\rangle\}$
and $\tau_m\in\mathrm{span}\{|j\rangle,|l\rangle\}$.

Now substitute $K_e=Y_e-|a_e\rangle\langle a_e|-|b_e\rangle\langle b_e|$ for each
cross edge in Eq.~(\ref{eq:edge_decomposition}). By definition of $\tilde c_x$,
the subtracted projectors sum to $\sum_x\tilde c_x|x\rangle\langle x|$, which
shifts weight $(1-\alpha)\tilde c_x$ off the diagonal term, so that
\begin{multline}
\alpha d_G\,\rho_{\alpha}=(1-\alpha)\Big[\sum_{e\,\mathrm{non\text{-}cross}}\!w_eK_e+\sum_{e\,\mathrm{cross}}w_eY_e\Big]\\
+\sum_x\big[(2\alpha-1)d_x-(1-\alpha)\tilde c_x\big]|x\rangle\langle x|.
\end{multline}
The bracket is a nonnegative combination of separable operators (row and column
edges are product operators, and the $Y_e$ are separable by
Eq.~(\ref{eq:Y_product_decomposition})). The diagonal coefficients are
nonnegative for all $x$ exactly when $\alpha\geq\alpha_{\mathrm{cert}}$, since
$(2\alpha-1)d_x\ge(1-\alpha)\tilde c_x$ is equivalent to
$\alpha\ge(d_x+\tilde c_x)/(2d_x+\tilde c_x)$. $\square$

\medskip
\noindent Proposition~1 is the case $\tilde c_x\equiv0$ of Proposition~2, where
$\alpha_{\mathrm{cert}}=1/2$. It is stated separately because it also gives
$\rho_\alpha^{T_B}=\rho_\alpha$ for all $\alpha$.
Since $d_x>0$ for all $x$, we have
$1/2\le\alpha_{\mathrm{cert}}<1$, so every connected graph has a nonempty
certified interval.
Because separable states are PPT, $\alpha_{\mathrm{cert}}\geq\alpha_{\star}$.
The condition is sufficient but not necessary, so PPT states with
$\alpha\in[\alpha_{\star},\alpha_{\mathrm{cert}})$ are not certified and are
excluded from the separable controls.

\section{Methodology}

\label{sec:methodology}

This section describes graph and state generation, criterion-based labeling, construction of certified-separable controls, symmetry-driven observable reduction, model training, and evaluation. The primary supervised task is distinguishing NPT from PPT states. Independent separable controls and PPT-entangled (PPTE) states are used to examine model
behavior beyond this binary classification task.

\subsection{Generation of Graph-Derived Bipartite Qutrit States}

Each sample is generated from a weighted, undirected graph on nine vertices, represented by an adjacency matrix $A\in\mathbb{R}^{9\times9}$. The graph-generation procedure combines random graphs with structured topologies, including paths, cycles, trees, stars, grids, complete bipartite graphs, regular and circulant graphs, complete graphs, and planted-block structures. Edge weights are sampled from unweighted, lognormal, clustered, and heavy-tailed distributions. The resulting adjacency matrices are symmetric, nonnegative, and have zero diagonal.

Candidate graphs are rejected if they are edgeless or disconnected, contain vertices with degrees below the prescribed threshold relative to the mean degree, or violate the required row/column support constraints associated with the $3\otimes3$ basis. Quotas across graph families and graph-property bins are used to limit overrepresentation of individual topologies. For each retained graph, the degree matrix $D$ and the corresponding $A_{\alpha}$ states are constructed according to Eqs.~(\ref{eq:total_degree})--(\ref{eq:a_alpha_state}).

The dataset comprises $175\,000$ graphs from two complementary classes, summarized in Table~\ref{tab:dataset}. The first class consists of $150\,000$ graphs whose physically admissible parameter intervals contain both NPT and PPT regions. Four NPT states and four PPT states are sampled from each graph, and an additional NPT state is sampled from each of these graphs. The second class comprises $25\,000$ graphs whose states remain PPT throughout the physically admissible $\alpha$ range, including graphs without cross edges. Six PPT states are sampled from each such graph.

\begin{table}[t]
\centering
\caption{Composition of the dataset. Each graph contributes the stated number of states per graph.}
\label{tab:dataset}
\begin{tabular}{lccccc}
\toprule
Graph class & Graphs & NPT & PPT & NPT states & PPT states \\
\midrule
Mixed-region & $150\,000$ & 5 & 4 & $750\,000$ & $600\,000$ \\
PPT-only & $25\,000$ & 0 & 6 & 0 & $150\,000$ \\
\midrule
Total & $175\,000$ & -- & -- & $750\,000$ & $750\,000$ \\
\bottomrule
\end{tabular}
\end{table}

Including graphs that remain PPT throughout the admissible parameter range broadens the representation of the $A_{\alpha}$ family. However, these graphs share the same diagonal across $\alpha$, potentially allowing a classifier to associate PPT labels predominantly with diagonal-related Gell-Mann features rather than learning the relevant coherence and correlation structure. Their contribution is therefore restricted to $150\,000$ states, corresponding to $10\%$ of the complete dataset (Table~\ref{tab:dataset}). To maintain class balance, the additional $150\,000$ NPT states are sampled from the existing mixed-region graph ensemble. The resulting dataset contains $750\,000$ NPT states and $750\,000$ PPT states, for a total of $1.5\times10^6$ states. Graph identifiers, adjacency matrices, graph-family labels, sampled $\alpha$ values, and threshold metadata are retained for subsequent graph-level splitting and analysis.

\subsection{Labeling of States Using the PPT Criterion}
\label{sec:labeling}

For each graph, the lower physicality threshold $\alpha_0$ is determined from the positivity condition $A_{\alpha}(G)\succeq0$. The transition threshold $\alpha_{\star}$ is obtained from the minimum eigenvalue of the appropriately degree-normalized partial-transpose adjacency matrix~\cite{hildebrand2008}. For a positive degree matrix $D$, define
\begin{equation}
\widetilde{A}=D^{-1/2}AD^{-1/2},
\qquad
\widetilde{A}_{T_B}=D^{-1/2}A^{T_B}D^{-1/2}.
\end{equation}
When the corresponding minimum eigenvalues are negative, the thresholds are
\begin{equation}
\alpha_0=\frac{\gamma_0}{1+\gamma_0},
\qquad
\alpha_{\star}=\frac{\gamma_{\star}}{1+\gamma_{\star}},
\end{equation}
where
\begin{equation}
\gamma_0=-\lambda_{\min}(\widetilde{A}),
\qquad
\gamma_{\star}=-\lambda_{\min}(\widetilde{A}_{T_B}).
\end{equation}
The threshold $\alpha_{\star}$ determines the onset of positivity of the partial transpose within the physically admissible parameter range. Graphs with both NPT and PPT regions satisfy
\begin{equation}
\alpha_{\star}-\alpha_0\geq10^{-3},
\qquad
1-\alpha_{\star}\geq10^{-3},
\label{eq:alpha_region_filter}
\end{equation}
ensuring that both regions have a non-negligible extent. Graphs that remain PPT throughout their physically admissible range are retained as a separate graph class, as described above.

The graph-dependent thresholds guide the sampling of $\alpha$, but final state labels are assigned using a direct eigenvalue test on $\rho_{\alpha}^{T_B}$. A state is labeled NPT-entangled, $y=1$, if
\begin{equation}
\label{eq:npt_label}
\lambda_{\min}(\rho_{\alpha}^{T_B})<-10^{-10};
\end{equation}
otherwise, it is labeled PPT, $y=0$. This direct test verifies the labels inferred from the graph-dependent thresholds and is applied to states from both graph classes. For the mixed-region graphs, the sampling strategy provides coverage of the NPT interval and the PPT interval, including states close to the transition. For graphs that remain PPT throughout the admissible range, all sampled states are assigned the PPT label following the same direct test.

\subsection{Generation of Certified-Separable Control States}
\label{sec:separable_control_generation}

Two independently generated control sets are used to evaluate false entanglement predictions on states with an explicit separability certificate. The first contains states generated from graphs without cross edges. Candidate graphs are constructed using the graph-generation procedure and all
cross edges are removed, and only valid connected graphs are retained. For each graph, states are sampled only in the certified region $\alpha\geq1/2$. By Proposition~1, these states admit a product-state decomposition and satisfy $\rho^{T_B}=\rho$. After physicality and certificate checks, the control set contains $100{,}000$ states.

The second control set contains graphs with cross edges. Candidate graphs are required to have a cross-edge fraction of at least $0.05$, and states are sampled in the certified region $\alpha\geq\alpha_{\mathrm{cert}}(G)$ defined in Eq.~(\ref{eq:alpha_cert}). The corresponding separability decomposition is explicitly verified, and candidate states are checked for physicality and positivity of the partial transpose. This procedure yields $100{,}000$ certified-separable control states. Keeping these graph constructions separate allows the evaluation to test whether false entanglement predictions depend on the structural presence of cross edges, rather than on proximity to the PPT boundary alone.

\subsection{Generation of PPT-Entangled States}
\label{sec:ppte_generation}

The training generator produces no CCNR-certified PPT-entangled states, and such states are rare in the $A_{\alpha}$ family. They are therefore obtained by a targeted search over graphs. Let $V(\rho)$ denote the ratio of the left- to the right-hand side of Eq.~(\ref{eq:zhang_extended_ccnr}), so that $V>1$ is a violation. For a graph $G$, the PPT region is $\alpha\geq\alpha_{\mathrm{PPT}}=\max(\alpha_0,\alpha_{\star})$.

The search starts from a graph drawn from the training graph generator. At each step the edge weights are multiplied by random lognormal factors, with an occasional single edge added or removed. The perturbed graph is kept if it satisfies the same connectivity and degree conditions as the training graphs and if $V$, evaluated at a state just above $\alpha_{\mathrm{PPT}}$, increases. The search stops when $V$ exceeds a preset target. Each graph found is then explored locally: perturbations that keep $V$ above the target are accepted, and a few of the visited graphs are retained.

For each retained graph, states are sampled along the PPT region on an $\alpha$ grid that is dense near $\alpha_{\mathrm{PPT}}$. A state is kept only if $\rho\succeq0$, $\rho^{T_B}\succeq0$ and $V>1$, each with a small numerical margin, and a fixed number of kept states, evenly spread along the grid, is taken per graph. All states are labeled PPT by the direct eigenvalue test of Sec.~\ref{sec:labeling}, and a random subset was rechecked in high-precision arithmetic.

\subsection{Reduction from 80 to 44 Features Using the Reality of the $A_{\alpha}$ States}
\label{sec:reduction_80_44}

The generalized Bloch representation of a two-qutrit state contains 80 observables, comprising local observables and correlations. For the canonical
$A_{\alpha}$-graph states considered here, both $A$ and $D$ are real, which means that
$\rho_{\alpha}=\rho_{\alpha}^{*}$. The eight Gell-Mann generators consist of five real matrices, $\{\lambda_1,\lambda_3,\lambda_4,\lambda_6,\lambda_8\}$, and three purely imaginary matrices, $\{\lambda_2,\lambda_5,\lambda_7\}$. Since the density
matrix is real, the expectation values of the purely imaginary generators vanish.
This eliminates three corresponding local observables for each subsystem. The
same reasoning applies to the correlation tensor, where all entries involving one real and one imaginary generator vanish. However, correlations involving two imaginary generators can remain nonzero because the tensor product of two purely imaginary generators is real.

The resulting representation contains five local observables for each subsystem, 25 Real$\times$Real correlations and nine Imaginary$\times$Imaginary
correlations, which reduces the number of nonzero observables from 80 to 44.
\begin{equation}
80\;\longrightarrow\;5+5+25+9=44.
\label{eq:80_to_44}
\end{equation}
This reduction follows directly from the real entries of the states and is not a statistical feature-selection procedure. We order the resulting 44-dimensional
feature vector as five local-$A$ components, five local-$B$ components, the Real$\times$Real correlations and the Imaginary$\times$Imaginary correlations. The other 36 observables vanish identically and are therefore excluded from the
model inputs.

\subsection{Machine-Learning Framework}

\label{sec:ml_models}

We use a multilayer perceptron (MLP) ensemble as the primary classifier and extreme gradient boosting (XGBoost) as a tree-based baseline~\cite{chen_guestrin2016}. Both models receive the same selected generalized-Bloch observables and use binary labels defined by the PPT criterion. The model output is interpreted as a score for the NPT class.

\subsubsection{Residual MLP Architecture and Hyperparameters}

For input vector $\mathbf{x}\in\mathbb{R}^{d}$, the MLP first projects the input to a hidden representation,
\begin{equation}
\mathbf{h}^{(0)}=W_{\mathrm{proj}}\mathbf{x}+\mathbf{b}_{\mathrm{proj}}.
\label{eq:mlp_projection}
\end{equation}
It then applies four residual hidden blocks~\cite{he2016},
\begin{align}
\mathbf{u}^{(\ell)}&=\operatorname{Dropout}_{p}\!\left[\operatorname{GELU}\!\left(W^{(\ell)}\mathbf{h}^{(\ell-1)}+\mathbf{b}^{(\ell)}\right)\right],\label{eq:mlp_block}\\
\mathbf{h}^{(\ell)}&=\mathbf{h}^{(\ell-1)}+\mathbf{u}^{(\ell)},\qquad \ell=1,\ldots,4,\label{eq:mlp_residual}
\end{align}
where each hidden layer has 256 units, the GELU activation~\cite{hendrycks2016} is used, and the dropout rate is $p=0.05$~\cite{srivastava2014}. The NPT probability is produced by a sigmoid output,
\begin{equation}
\hat p_{\mathrm{NPT}}(\mathbf{x})=\sigma\!\left(\mathbf{w}_{o}^{\mathsf T}\mathbf{h}^{(4)}+b_o\right).
\label{eq:mlp_output}
\end{equation}
Five independently initialized networks, with seeds $10,20,30,40,50$, are trained and their output probabilities are averaged~\cite{lakshminarayanan2017}:
\begin{equation}
\hat p_{\mathrm{NPT}}(\mathbf{x})=\frac{1}{5}\sum_{k=1}^{5}\hat p_{\mathrm{NPT}}^{(k)}(\mathbf{x}).
\label{eq:ensemble_probability}
\end{equation}
The network is optimized using Adam~\cite{kingma_ba2015}, and the training settings are listed in Table~\ref{tab:mlp_hyperparameters}.

\begin{table}[t]
\centering
\caption{Hyperparameters of the residual MLP ensemble.}
\label{tab:mlp_hyperparameters}
\begin{tabular}{lc}
\toprule
Parameter & Value \\
\midrule
Input dimension & 44 \\
Projection layer width & 256 \\
Residual hidden-layer width & 256 \\
Residual hidden blocks & 4 \\
Hidden activation & GELU \\
Dropout rate & 0.05 \\
Optimizer & Adam \\
Initial learning rate & $5\times10^{-4}$ \\
Batch size & 1024 \\
Maximum epochs & 300 \\
Ensemble size & 5 \\
Early-stopping metric & Validation ROC--AUC \\
Early-stopping patience & 20 epochs \\
Reduce-LR factor / patience & 0.5 / 5 epochs \\
Minimum learning rate & $10^{-6}$ \\
\bottomrule
\end{tabular}
\end{table}

\subsubsection{XGBoost Architecture and Hyperparameters}

XGBoost provides a non-neural baseline based on gradient-boosted decision trees. For input $\mathbf{x}$, its score is represented as an additive ensemble of trees,
\begin{equation}
f(\mathbf{x})=\sum_{k=1}^{K}f_k(\mathbf{x}),
\label{eq:xgb_model}
\end{equation}
where each $f_k$ is a regression tree. The classifier uses the binary logistic objective and is trained on the unstandardized observable features, without early stopping. Its hyperparameters are listed in Table~\ref{tab:xgb_hyperparameters}.

\begin{table}[t]
\centering
\caption{XGBoost hyperparameters.}
\label{tab:xgb_hyperparameters}
\begin{tabular}{lc}
\toprule
Parameter & Value \\
\midrule
Number of trees ($n_{\mathrm{estimators}}$) & 2400 \\
Maximum tree depth & 12 \\
Learning rate & 0.025 \\
Subsample ratio & 0.85 \\
Column-sampling ratio & 0.85 \\
Minimum child weight & 3 \\
Gamma & 0.03 \\
$L_2$ regularization ($\lambda$) & 3.0 \\
$L_1$ regularization ($\alpha$) & 0.05 \\
Tree construction method & Histogram \\
Maximum histogram bins & 512 \\
Evaluation metric & ROC--AUC \\
Random state & 42 \\
Parallel jobs & $-1$ (all available) \\
\bottomrule
\end{tabular}
\end{table}

\subsubsection{Graph-Level Data Splitting and Standardization}

\label{sec:data_split}

The main dataset contains multiple states for each graph, so the data are split at the graph level rather than at the individual-state level. Approximately 60\% of graph groups are assigned to training, 20\% to validation, and 20\% to the held-out test set. All states from a given graph are kept in a single partition to prevent near-related states from the same graph appearing in both training and evaluation~\cite{kapoor_narayanan2023}. The split is stratified to maintain graph-family representation as closely as practicable. Feature standardization is fitted using the training subset only, and the resulting transformation is applied unchanged to validation and test data.

\subsubsection{MLP Ensemble Training}

Five residual MLPs are trained independently using the architecture defined in Sec.~\ref{sec:ml_models} and the hyperparameters described above. The model predicts the probability of the NPT class. Binary cross-entropy is minimized, and model selection is based on validation ROC--AUC. The final ensemble score is the mean of the five model probabilities. Monte Carlo dropout is retained during repeated inference passes to estimate prediction variability~\cite{gal_ghahramani2016}. Thirty stochastic passes are used for test and independent-evaluation predictions.

\subsubsection{XGBoost Training}

The XGBoost baseline is trained using the same graph-level train/validation/test partitions and the same 44-feature representation. Its hyperparameters are fixed as specified in Table~\ref{tab:xgb_hyperparameters}, and ROC--AUC is used as the evaluation metric. This provides a comparison between the residual neural-network ensemble and a tree-based classifier without changing the state labels or data partitions.

\subsection{Evaluation Procedure}

\subsubsection{Evaluation on the Held-Out Test Set}

The first evaluation uses the held-out portion of the criterion-labeled dataset, containing graphs that were not used to fit the model. The reference target is the direct PPT/NPT label obtained from the partial-transpose eigenvalues. Accuracy, ROC--AUC, precision, recall, F$_1$ score, and Brier score are computed from the held-out predictions. At the fixed classification threshold of 0.5, predicted probabilities at or above the threshold are assigned to the NPT class, and lower probabilities are assigned
to the PPT class.

\subsubsection{MI- and SHAP-Based Feature Analysis and Reduced-Feature Models}
\label{sec:feature_selection_methodology}

To investigate the possibility of reducing the number of input observables while retaining the classification performance of the full-feature model, we employ mutual information (MI) and SHapley Additive exPlanations (SHAP) for feature analysis and selection. Both analyses are performed using the training split only, without using the held-out test data for feature ranking or selection.

MI is estimated between each observable and the PPT/NPT class label, providing a measure of the statistical dependence between individual features and the classification target. Features are ranked according to their estimated MI scores. In parallel, SHAP values are calculated for the trained full-feature MLP, and the mean absolute SHAP value of each feature is used to obtain a global feature-importance ranking~\cite{lundberg_lee2017}.

The resulting rankings are used to construct reduced feature representations, which are subsequently used to train separate MLP ensemble and XGBoost models. The models are trained using the same graph-level data partitions and the respective configurations described in Sec.~\ref{sec:ml_models}. The MLP inputs are standardized using a scaler fitted exclusively on the corresponding training features, whereas XGBoost is trained on the unstandardized features. All reduced-feature models are evaluated on the same held-out certified test set.

\subsubsection{Negativity-Based Performance Analysis}

Negativity, defined in Eqs.~(\ref{eq:negativity})--(\ref{eq:negativity_eigenvalues}), is calculated only after model training and is not used as a training target. The predicted NPT probability and classification error are analyzed as functions of negativity by grouping evaluated states into negativity bins. This reveals whether model confidence and error vary with NPT entanglement strength, particularly near the PPT boundary. Since negativity is zero for both separable and PPT-entangled states, this analysis characterizes sensitivity to NPT strength rather than providing a complete entanglement measure across all states.

\subsubsection{Evaluation on PPT-Entangled States}
\label{sec:ppt_be_evaluation}

Model behavior beyond the supervised PPT/NPT classification task is evaluated using an independent dataset of $100{,}000$ PPTE states. Each state satisfies $\rho\succeq0$ and $\rho^{T_B}\succeq0$ and violates the enhanced CCNR inequality in Eq.~(\ref{eq:zhang_extended_ccnr}), thereby satisfying the enhanced CCNR criterion.

We also use two additional datasets, each containing $100{,}000$ certified-separable states, as controls. One is generated from graphs without cross edges and the other from graphs with cross edges. The minimum eigenvalue of the partial transpose is used to compare the model predictions across all three datasets. For this comparison, an NPT prediction is considered the expected response for PPT-entangled states, while a PPT prediction is expected for the separable controls. We report the fraction of predictions matching these expected responses as the accuracy, while the fraction of separable states classified as NPT gives the false entanglement rate.

\section{Results and Discussion}
\label{sec:results}

Unless stated otherwise, results in this section are obtained on then \emph{certified test set}, the graph-level held-out test set of Sec.~\ref{sec:data_split}, in which every state carries a PPT/NPT label assigned
by the direct eigenvalue test of Eq.~(\ref{eq:npt_label}). Class predictions use
the fixed threshold of 0.5.

\subsection{Baseline Performance of the Full and Correlation-Tensor Representations}
\label{sec:baseline_results}

We first establish the baseline performance of the multilayer perceptron (MLP) ensemble trained on the full 44-feature representation of the canonical $A_{\alpha}$ state family. This representation contains the ten nonvanishing local observables together with the thirty-four nonvanishing correlation-tensor components.

Since entanglement is a property of correlations between subsystems, one may ask whether the correlation tensor alone suffices for PPT/NPT classification, which would make the local observables unnecessary and give a more compact measurement description. To test this, we remove the ten local observables and retrain on the thirty-four correlation-tensor components. Both the MLP ensemble and XGBoost are evaluated on the two representations; Table~\ref{tab:baseline_44_34} gives the results.

\begin{table*}[t]
\centering
\caption{
Held-out test-set performance of the full 44-feature representation
and the 34-feature correlation-tensor representation, obtained by removing
the ten local observables. Precision, recall, and F$_1$ score are reported
for the MLP ensemble only.
}
\label{tab:baseline_44_34}
\small
\resizebox{\textwidth}{!}{%
\begin{tabular}{llrcccccc}
\toprule
Classifier & Representation & Features & Accuracy & ROC--AUC
& Brier score & Precision & Recall & F$_1$ score \\
\midrule
MLP ensemble & Full representation & 44
& 95.73\% & 0.9927 & 0.0331 & 0.9596 & 0.9548 & 0.9572 \\
MLP ensemble & Correlation tensor & 34
& 88.06\% & 0.9562 & 0.0848 & 0.8897 & 0.8687 & 0.8791 \\
\addlinespace
XGBoost & Full representation & 44
& 86.27\% & 0.9443 & 0.0953 & -- & -- & -- \\
XGBoost & Correlation tensor & 34
& 84.46\% & 0.9312 & 0.1064 & -- & -- & -- \\
\bottomrule
\end{tabular}%
}
\end{table*}

The full 44-feature MLP reaches an accuracy of $95.73\%$ and a ROC--AUC of $0.9927$. Its errors are nearly balanced between classes: of the 299,892 test states, 6,025 PPT states are assigned to the NPT class and 6,771 NPT states to the PPT class, consistent with the precision of $0.9596$ and recall of $0.9548$. Removing the local observables lowers the MLP accuracy to $88.06\%$, a decrease of $7.67$ percentage points, lowers the ROC--AUC by $0.0365$, and raises the Brier score by $0.0517$. The correlation tensor therefore retains substantial predictive information, but the local observables still contribute significantly to the MLP's performance.

XGBoost shows the same direction of change with a smaller magnitude: its accuracy decreases from $86.27\%$ to $84.46\%$ ($1.81$ percentage points), its ROC--AUC from $0.9443$ to $0.9312$, and its Brier score increases from $0.0953$ to $0.1064$. In both representations the MLP outperforms XGBoost on accuracy, ROC--AUC, and Brier score, by $9.47$ percentage points on the full representation and $3.60$ on the correlation-tensor representation.

Since removing features by physical category costs substantial accuracy, we next consider data-driven selection of feature subsets based on mutual information (MI) and SHapley Additive exPlanations (SHAP).

\subsection{Mutual Information and SHAP-Based Feature Analysis}
\label{sec:mi_shap_analysis}

To examine how class-relevant information is distributed among the 44 nonvanishing observables, we use two complementary measures. MI quantifies the marginal statistical dependence between an individual feature and the PPT/NPT label, whereas SHAP quantifies the contribution of each feature to the predictions of the trained MLP. Both rankings are computed on the training split only. The two methods give substantially different rankings, most strikingly for the observables built from the diagonal generators $\lambda_3$ and $\lambda_8$.

\subsubsection{Mutual Information Analysis}

\begin{figure}[t]
\centering
\includegraphics[width=\columnwidth]{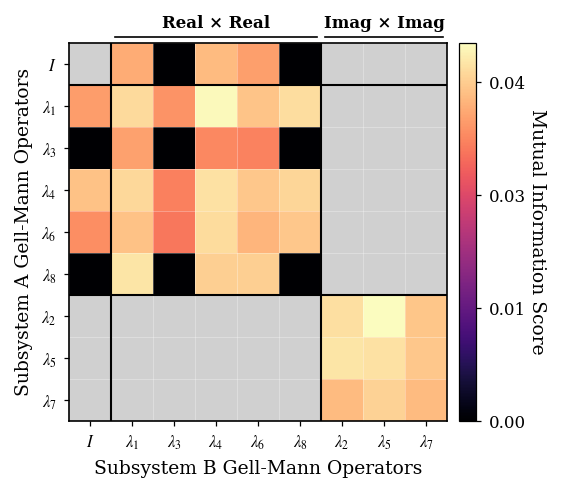}
\caption{
Mutual-information scores of the 44 nonvanishing generalized Bloch
observables, arranged by subsystem-$A$ (rows) and subsystem-$B$ (columns)
Gell-Mann operator. Gray cells are the 36 observables that vanish for the real
$A_{\alpha}$ states. The eight features built from $\lambda_3$ and $\lambda_8$
only (black) have an estimated MI of zero.
}
\label{fig:mi_ranking_heatmap}
\end{figure}

Figure~\ref{fig:mi_ranking_heatmap} shows the MI score of every feature. The 36 features with nonzero estimated MI have scores between $0.036$ and $0.050$. The two highest are the off-diagonal--off-diagonal correlations $\lambda_2\otimes\lambda_5$ ($0.0502$) and $\lambda_1\otimes\lambda_4$ ($0.0498$). Correlations between off-diagonal generators in both the Real$\times$Real and Imaginary$\times$Imaginary sectors occupy most of the top of the ranking, with these 18 features having a mean MI of $0.0457$, compared with $0.0419$ for the 12 mixed diagonal--off-diagonal correlations and $0.0411$ for the six off-diagonal local observables.

In contrast, the eight diagonal-generator features
\begin{equation}
\begin{aligned}
&\lambda_3\otimes I,\quad
\lambda_8\otimes I,\quad
I\otimes\lambda_3,\quad
I\otimes\lambda_8,\\
&\lambda_3\otimes\lambda_3,\quad
\lambda_3\otimes\lambda_8,\quad
\lambda_8\otimes\lambda_3,\quad
\lambda_8\otimes\lambda_8
\end{aligned}
\end{equation}
have an estimated MI of zero. We therefore retain the 36 features with nonzero estimated MI as the MI-36 representation, which avoids an arbitrary cutoff among the zero-MI features.

\subsubsection{SHAP Analysis of Learned Feature Importance}

\begin{figure}[t]
\centering
\includegraphics[width=\columnwidth]{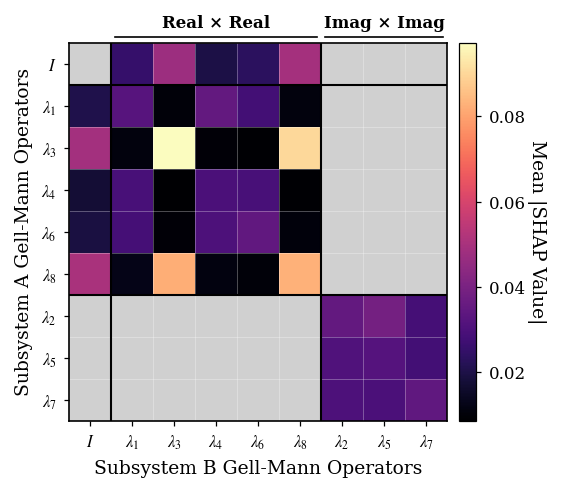}
\caption{
Mean absolute SHAP values of the 44 nonvanishing generalized Bloch observables
for the full-feature MLP, arranged as in Fig.~\ref{fig:mi_ranking_heatmap}.
The eight diagonal-generator features, which have an estimated MI of zero, occupy the
eight highest SHAP positions.
}
\label{fig:shap_ranking_heatmap}
\end{figure}

Unlike MI, SHAP measures how the trained network uses each feature when producing its output. Figure~\ref{fig:shap_ranking_heatmap} shows the mean absolute SHAP value of each of the 44 observables for the full-feature MLP.

The same eight observables that have an estimated MI of zero occupy the top eight SHAP positions, with mean $|\mathrm{SHAP}|$ values ranging from $0.048$ to $0.097$. The largest values belong to the diagonal--diagonal correlations $\lambda_3\otimes\lambda_3$ ($0.097$), $\lambda_3\otimes\lambda_8$ ($0.090$), $\lambda_8\otimes\lambda_8$ ($0.083$) and $\lambda_8\otimes\lambda_3$ ($0.082$). The next feature, $\lambda_2\otimes\lambda_5$, has a value of $0.039$. At the other end of the SHAP ranking, the 12 mixed diagonal--off-diagonal correlations occupy the last twelve positions, with values ranging from $0.0086$ to $0.0125$. Features with no estimated marginal dependence on the label are thus assigned the greatest importance by the trained network, while those with the highest MI are only moderately important to it.

This contrast reflects the difference between marginal feature--label dependence and model-specific attribution. A zero MI estimate does not mean that a feature is unused by a trained model, and a high SHAP attribution does not show that a feature independently identifies entanglement, since dependence, redundancy and interactions among features all affect attribution. Part of the zero MI estimate also arises from the sampling design. Because several states are drawn from each graph, a feature that remains constant within a graph has no marginal dependence on the label within the mixed-region graphs. This does not, however, explain why the network assigns the highest attribution to these features.

The structure of the $A_\alpha$ family suggests a more specific explanation. The eight diagonal-generator observables, together with the identity, determine the diagonal of the density matrix, which for $A_\alpha$ states is the normalized degree sequence of the graph and does not depend on $\alpha$. They are therefore constant across all states generated from the same graph and vary only between graphs. The remaining 36 observables are linear functions of the off-diagonal entries of $\rho_\alpha$ and span them completely. Since the diagonal of $\rho_\alpha$ is fixed by these entries for $A_\alpha$ states, the 36 non-diagonal observables are informationally complete for this family, and we expect the MI-36 representation to retain most of the performance of the full 44-feature model. The result for MI-36 reported below is consistent with this expectation.

We therefore hypothesize that the diagonal-generator observables are used by the network as graph-level information, which may include characteristics associated with whether a graph possesses a PPT-only region, rather than as state-level information that separates PPT from NPT states within a mixed-region graph. Under this hypothesis, their high SHAP importance need not reflect an ability to distinguish PPT and NPT states within a mixed-region graph. We investigate this hypothesis using a separate model trained exclusively on these eight observables in the following subsection.

\subsubsection{Diagnostic Evaluation of Zero-MI Features and Graph-Level Dependence}
\label{sec:zero_mi_diagnostic}

To investigate the hypothesis that the eight observables with an estimated MI of zero encode graph-dependent information, we trained separate MLP ensemble and XGBoost models using only these eight features. Unlike the MI- and SHAP-selected representations, which retain features according to their estimated individual relevance or model attribution, this representation deliberately retains only the observables with an estimated marginal mutual information of zero. The overall test-set performance of both models is included in Table~\ref{tab:feature_selection_results}.

Since these eight observables remain unchanged across states generated from the same graph, a model trained exclusively on them cannot capture variations in the PPT/NPT character of states along $\alpha$ within a given graph. To investigate whether their predictive behavior is instead associated with the graph-level structure of the dataset, we further evaluated the MLP ensemble separately on mixed-region and PPT-only graphs using the graph metadata.

The certified test set was divided into 29,964 mixed-region graphs, contributing 269,676 states, and 5,036 PPT-only graphs, contributing 30,216 states. All 30,216 states from the PPT-only graphs belonged to the PPT class. Table~\ref{tab:zero_mi_region_results} summarizes the resulting classification performance.

\begin{table}[t]
\centering
\caption{
Certified test-set performance of the eight-feature MLP ensemble,
evaluated separately on mixed-region and PPT-only graphs. The certified test
set is the graph-level held-out test set, with labels assigned by the direct
eigenvalue test of Eq.~(\ref{eq:npt_label}).
}
\label{tab:zero_mi_region_results}
\small
\begin{tabular}{lccc}
\toprule
Subset & Accuracy & ROC--AUC & Brier score \\
\midrule
Mixed-region graphs
& 53.91\% & 0.5001 & 0.2522 \\
PPT-only graphs
& 78.83\% & -- & 0.1242 \\
\bottomrule
\end{tabular}
\end{table}

For the mixed-region subset, the MLP achieves an accuracy of $53.91\%$, a ROC--AUC of $0.5001$, and a Brier score of $0.2522$. The ROC--AUC is effectively at the random-classification level, indicating that the eight features provide virtually no ability to distinguish PPT from NPT states across this subset. Furthermore, NPT states constitute $55.56\%$ of the mixed-region test set. A classifier that predicts every state as NPT would therefore achieve an accuracy of $55.56\%$, exceeding the observed accuracy of the eight-feature model. The results indicate that these observables do not provide meaningful state-level discrimination within the mixed-region population.

The behavior is different for the PPT-only subset. The model achieves an accuracy of $78.83\%$ and a Brier score of $0.1242$. Since this subset contains exclusively PPT states, ROC--AUC is undefined. The accuracy therefore directly represents the fraction of PPT states correctly classified by the model. This comparatively higher accuracy suggests that the eight observables contain graph-dependent information that can help identify characteristics associated with PPT-only graphs, even though they provide virtually no discrimination between PPT and NPT states within mixed-region graphs.

The overall performance must therefore be interpreted in light of the underlying graph composition rather than as evidence of a general PPT/NPT classification capability of these eight features.

\subsubsection{Performance of MI-, SHAP-, and Zero-MI Representations}
\label{sec:reduced_model_results}

To determine whether the feature rankings translate into predictive performance, MLP and XGBoost models were evaluated on reduced feature subsets: first the 36 features with nonzero estimated MI and the 36 highest-ranked SHAP features, then the 32 highest-ranked features for each method. In addition, models trained using only the eight features with an estimated MI of zero were evaluated as a control representation. Table~\ref{tab:feature_selection_results} gives the results.

\begin{table*}[t]
\centering
\caption{
Held-out test-set performance of MI- and SHAP-selected feature subsets
and the eight-feature zero-MI representation. Precision, recall, and
F$_1$ score are reported for the MLP ensemble only.
}
\label{tab:feature_selection_results}
\small
\resizebox{\textwidth}{!}{%
\begin{tabular}{llrcccccc}
\toprule
Classifier & Feature selection & Features & Accuracy & ROC--AUC
& Brier score & Precision & Recall & F$_1$ score \\
\midrule
MLP ensemble & MI: nonzero features & 36
& 94.87\% & 0.9897 & 0.0395 & 0.9535 & 0.9433 & 0.9484 \\
XGBoost & MI: nonzero features & 36
& 84.95\% & 0.9345 & 0.1037 & -- & -- & -- \\
\addlinespace
MLP ensemble & SHAP: top-ranked features & 36
& 94.22\% & 0.9878 & 0.0429 & 0.9448 & 0.9392 & 0.9420 \\
XGBoost & SHAP: top-ranked features & 36
& 86.16\% & 0.9432 & 0.0962 & -- & -- & -- \\
\addlinespace
MLP ensemble & MI: top-ranked features & 32
& 87.21\% & 0.9528 & 0.0883 & 0.8794 & 0.8621 & 0.8707 \\
XGBoost & MI: top-ranked features & 32
& 84.28\% & 0.9297 & 0.1077 & -- & -- & -- \\
\addlinespace
MLP ensemble & SHAP: top-ranked features & 32
& 93.42\% & 0.9847 & 0.0481 & 0.9367 & 0.9311 & 0.9339 \\
XGBoost & SHAP: top-ranked features & 32
& 85.98\% & 0.9426 & 0.0968 & -- & -- & -- \\
\addlinespace
MLP ensemble & Zero-MI features & 8
& 56.42\% & 0.5801 & 0.2393 & 0.5405 & 0.8520 & 0.6614 \\
XGBoost & Zero-MI features & 8
& 55.36\% & 0.5746 & 0.2414 & -- & -- & -- \\
\bottomrule
\end{tabular}%
}
\end{table*}

At 36 features, the MI-36 MLP reaches an accuracy of $94.87\%$ and a ROC--AUC of $0.9897$, against $94.22\%$ and $0.9878$ for SHAP-36; MI-36 is also better on Brier score ($0.0395$ against $0.0429$), precision and recall. Relative to the full 44-feature MLP, removing the eight features with an estimated MI of zero therefore costs only $0.86$ percentage points of accuracy, so that the 36 off-diagonal observables recover nearly the full performance of the 44-feature model. The XGBoost ordering at 36 features is the reverse ($84.95\%$ for MI-36 and $86.16\%$ for SHAP-36).

The ordering reverses for the MLP at 32 features. The SHAP-32 MLP reaches $93.42\%$ accuracy and $0.9847$ ROC--AUC, whereas MI-32 reaches $87.21\%$ and $0.9528$: SHAP-32 exceeds MI-32 by $6.21$ percentage points in accuracy and $0.0319$ in ROC--AUC, with a lower Brier score ($0.0481$ against $0.0883$). XGBoost shows the same ordering ($85.98\%$ against $84.28\%$), but with a smaller gap of $1.70$ percentage points. The two 32-feature subsets differ in composition: SHAP-32 contains the eight diagonal-generator features, the 18 off-diagonal--off-diagonal correlations and the six off-diagonal local observables, and discards the 12 mixed correlations, whereas MI-32 discards the eight diagonal-generator features and the four mixed correlations with the lowest MI. The highest-ranked individual MI features therefore do not yield the best-performing 32-feature subset, whereas retaining the features to which the trained network assigns the greatest attribution does.

Relative to the 44-feature MLP, SHAP-32 uses 12 fewer features at a cost of $2.32$ percentage points in accuracy and $0.0080$ in ROC--AUC; its Brier score increases from $0.0331$ to $0.0481$. MI-36 retains higher performance than SHAP-32 but uses four more features.

The XGBoost accuracy lies between $55.36\%$ and $86.16\%$ across the reduced representations considered, with the lowest accuracy obtained by the eight-feature zero-MI model. The MLP outperforms XGBoost on accuracy, ROC--AUC and Brier score for every representation, with accuracy differences ranging from $1.06$ percentage points for the zero-MI-8 representation to $9.92$ percentage points for MI-36.

Taken together, the eight diagonal-generator features carry graph-level but not within-graph information, the 36 off-diagonal observables are informationally complete for this family, and SHAP selects features by how the trained network uses them, which is why the SHAP-selected subset outperforms the MI-selected subset at 32 features.

\subsection{Negativity-Based Analysis}
\label{sec:negativity_analysis}

To relate the learned decision function to a continuous physical measure of NPT entanglement, we examine the dependence of the model output on the negativity $\mathcal N(\rho)$ of Eq.~(\ref{eq:negativity}). Negativity is computed only after model training and is neither an input nor a training target. It vanishes for every PPT state and increases with the magnitude of the negative part of the spectrum of $\rho^{T_B}$. The analysis is performed for the full 44-feature, MI-36 and SHAP-32 models. The quantitative values below are read from the figures and are therefore approximate.

\subsubsection{Predicted NPT Probability as a Function of Negativity}

\begin{figure}[t]
\centering
\includegraphics[width=\columnwidth]{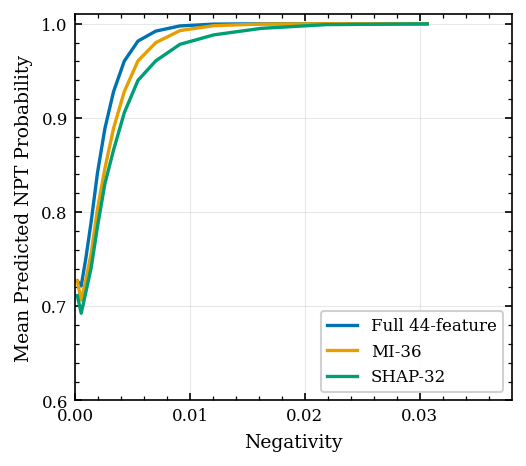}
\caption{
Mean predicted NPT probability as a function of negativity
for the full 44-feature, MI-36, and SHAP-32 models.
}
\label{fig:probability_negativity}
\end{figure}

Figure~\ref{fig:probability_negativity} shows the mean predicted NPT probability, that is, the probability assigned to class 1, as a function of negativity.

For all three models, the mean predicted NPT probability is approximately $0.7$ at the smallest negativities, decreases slightly around $\mathcal N\sim5\times10^{-4}$, and subsequently increases with negativity. At $\mathcal N\approx0.005$ it is approximately $0.98$ for the full model, $0.96$ for MI-36 and $0.94$ for SHAP-32. The full and MI-36 models exceed $0.99$ by $\mathcal N\approx0.01$, while SHAP-32 approaches unity more slowly, and all three curves converge to $1$ at large negativity. The model output therefore shows an overall positive association with the magnitude of NPT entanglement, a quantity that was not part of the training targets, and the reduced representations preserve this trend~\cite{koutny2023}.

This is an association between model output and negativity, not evidence that the network has learned a general entanglement measure.

\subsubsection{Classification Error as a Function of Negativity}

\begin{figure}[t]
\centering
\includegraphics[width=\columnwidth]{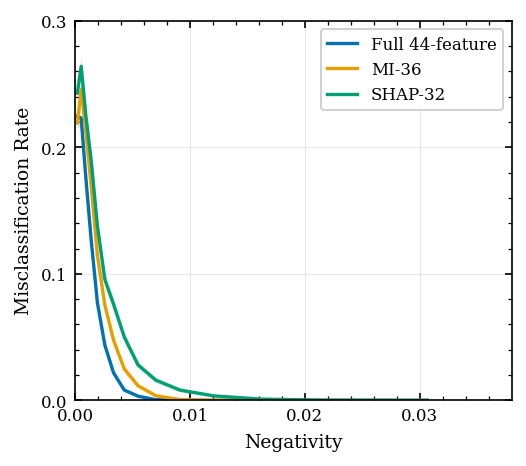}
\caption{
Misclassification rate as a function of negativity
for the full 44-feature, MI-36, and SHAP-32 models.
}
\label{fig:error_negativity}
\end{figure}

Figure~\ref{fig:error_negativity} shows the binned misclassification rate for the same three models, evaluated against the PPT/NPT labels.

The misclassification rate is largest at the smallest negativities, at approximately $0.2$--$0.27$ for all three models, and decreases rapidly with increasing negativity. It falls below $10\%$ by $\mathcal N\approx0.002$--$0.003$ and below $1\%$ by $\mathcal N\approx0.006$ for the full model, $\approx0.007$ for MI-36 and $\approx0.009$ for SHAP-32. Above $\mathcal N\approx0.01$ the error is close to zero for all three models. The ordering of the curves follows that of the test-set accuracy: the full model has the lowest error, followed by MI-36 and then SHAP-32, with the differences most apparent in the zero- and weak-negativity region.

The classification difficulty is therefore concentrated in the zero- and low-negativity region, near the PPT boundary, and the reduced representations differ from the full model there rather than at large negativity. The zero-negativity region includes PPT states, whose classification errors contribute to the misclassification rate at this end of the analysis, while small positive negativities correspond to weakly NPT states. Since negativity vanishes for every PPT state, it cannot distinguish between different PPT states or reveal how their classification errors vary with other properties of these states. Nevertheless, the inclusion of PPT states in this analysis allows their overall classification errors to be reflected in the zero-negativity region.

\subsection{Diagnostic Evaluation on PPT-Entangled States with Certified-Separable Controls}
\label{sec:be_evaluation}

The supervised task in this work is PPT/NPT classification within the $A_\alpha$ family, and the models are trained only on PPT/NPT labels. As a separate, independent diagnostic, we examine how models trained under the sampling design of Sec.~\ref{sec:methodology} respond to PPT-entangled states, which are labeled PPT in the supervised task although they are entangled. We use $100{,}000$ PPTE states, that is, PPT states certified as entangled by the enhanced CCNR criterion~\cite{zhang2008}. None of these states was used in training, and the training data contain no PPT-entangled states of this kind: applying the enhanced CCNR criterion of Theorem~1 to the PPT-labeled training states, we found none that violate Eq.~(\ref{eq:zhang_extended_ccnr}). This evaluation is exploratory and is not used to select or tune any model.

A high NPT score on these states could reflect a bias of the classifiers toward the entangled class, or merely an unreliable response at the small partial-transpose eigenvalues where the PPTE states lie. To help distinguish the two, we compare the PPTE states with two sets of $100{,}000$ states that are separable by construction (Sec.~\ref{sec:separable_theory}), generated from graphs without and with cross edges. The PPTE states are divided into ten bins of minimum partial-transpose eigenvalue, defined as their deciles ($10^{-6}$ to $1.4\times10^{-2}$), and each separable set is populated with $10{,}000$ states per bin. At fixed eigenvalue the sets are then equally close to the PPT boundary and differ in whether they are entangled. For the no-cross-edge control $\rho^{T_B}=\rho$, so the PPT boundary coincides
with the boundary of the state space and no NPT region lies beyond it.

Table~\ref{tab:ppt_entangled_eval} gives the results. Accuracy is the fraction of states assigned to the expected class (the NPT class for the PPTE states, the PPT class for the separable controls), and the ROC--AUC separates the PPTE states from the stated control. Since the PPTE states are PPT, the expected class for them refers to their entanglement and not to their supervised label.

\begin{table}[t]
\centering
\caption{
Performance on $100{,}000$ PPTE states and on two sets of
$100{,}000$ certified-separable controls spanning the same eigenvalue range.
Accuracy is the fraction assigned to the expected class (NPT for the PPTE states,
PPT for the controls); ROC--AUC separates the PPTE states from the control.
}
\label{tab:ppt_entangled_eval}
\small
\begin{tabular}{llccc}
\toprule
Model & State set & Accuracy & Brier & AUC \\
\midrule
Full 44 & PPTE & 99.985\% & 0.0006 & -- \\
& No cross edges & 73.77\% & 0.192 & 0.990 \\
& Cross edges & 86.06\% & 0.095 & 0.999 \\
\addlinespace
MI-36 & PPTE & 99.994\% & 0.0003 & -- \\
& No cross edges & 77.20\% & 0.168 & 0.994 \\
& Cross edges & 99.98\% & 0.0006 & 1.000 \\
\addlinespace
SHAP-32 & PPTE & 99.983\% & 0.0006 & -- \\
& No cross edges & 84.99\% & 0.108 & 0.996 \\
& Cross edges & 92.98\% & 0.050 & 1.000 \\
\bottomrule
\end{tabular}
\end{table}

\begin{figure}[t]
\centering
\includegraphics[width=\columnwidth]{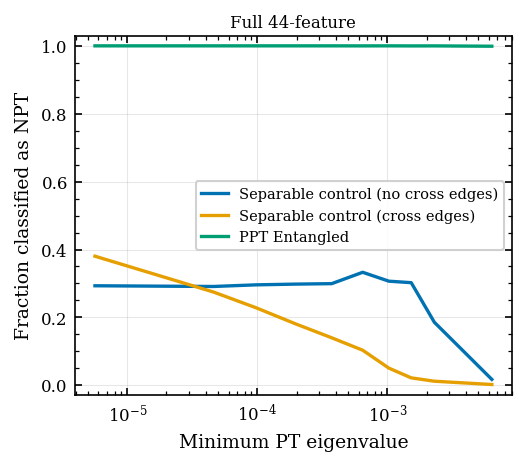}
\caption{
NPT-class response of the full 44-feature MLP ensemble as a function of the minimum
eigenvalue of the partial transpose. Each point is the fraction of the $10{,}000$ states of
a given set in one of ten shared eigenvalue bins (the deciles of the PPT-entangled
states) that the ensemble assigns to the NPT class at threshold $0.5$. The curves
show the PPTE states and the two certified-separable controls. All states are PPT.
}
\label{fig:be_full44}
\end{figure}

\begin{figure}[t]
\centering
\includegraphics[width=\columnwidth]{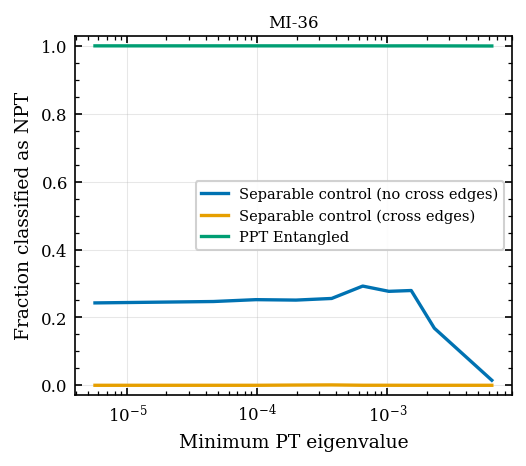}
\caption{
NPT-class response of the MI-36 MLP ensemble (all features except the eight
diagonal-generator observables), shown as in Fig.~\ref{fig:be_full44}.
}
\label{fig:be_mi36}
\end{figure}

\begin{figure}[t]
\centering
\includegraphics[width=\columnwidth]{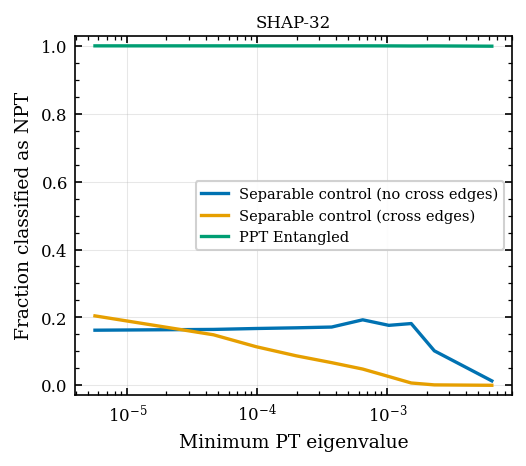}
\caption{
NPT-class response of the SHAP-32 MLP ensemble, shown as in
Fig.~\ref{fig:be_full44}.
}
\label{fig:be_shap32}
\end{figure}

All three models exhibit an NPT-like response to the PPT-entangled states, whereas the majority of the separable control states are assigned to the PPT class~\cite{goes2021,hiesmayr2021}. Figures~\ref{fig:be_full44}--\ref{fig:be_shap32} show this in each eigenvalue bin: the NPT-class fraction for the PPT-entangled states stays above $99.8\%$ throughout, whereas the cross-edge control, for the full and SHAP-32 models, is flagged as NPT at a rate that is largest near the PPT boundary (up to $38\%$ and $20\%$) and decreases with increasing eigenvalue. MI-36 flags at most $0.11\%$ of the cross-edge control in any bin. The no-cross-edge control is harder: its rate of NPT assignment is roughly constant ($16$--$33\%$) over most of the range and falls only in the two highest bins.

The consistent NPT assignment of the PPT-entangled states shows a clear tendency of the models to assign them to the entangled class, even though they are PPT. Since the separable controls at the same eigenvalues are mostly assigned to the PPT class, this tendency is not explained solely by the proximity of the PPTE states to the PPT boundary. One possible interpretation is that the models have picked up structure associated with entanglement beyond the PPT/NPT distinction on which they were trained. We regard this as a possibility and not as an established result. The response is not exact, as the residual NPT assignments on the separable controls show, and the controls cover only two families of separable states that were generated differently from the PPTE states, so differences other than entanglement cannot be excluded. These results therefore do not show that a classifier trained on PPT/NPT labels learns entanglement in general; the full limitations are given in Sec.~\ref{sec:conclusion}.

Among the three models, MI-36, which is trained on all features except the eight diagonal-generator observables, shows the strongest separation in this diagnostic: it has the highest rate of NPT assignment for the PPTE states, the lowest rate of NPT assignment on the cross-edge control ($0.02\%$, against $13.94\%$ for the full model and $7.02\%$ for SHAP-32), and the cleanest separation of the two sets. On the cross-edge control it is nearly perfect. SHAP-32 is better on the no-cross-edge control ($15.01\%$ false NPT assignment, against $22.80\%$ for MI-36). Why the diagonal-generator observables affect this behavior remains to be established.

\section{Conclusion}
\label{sec:conclusion}

We have studied PPT/NPT classification of two-qutrit states derived from weighted graphs, using neural-network and gradient-boosting classifiers which were trained solely on the PPT/NPT labels from a small set of Gell-Mann expectation values. Because the $A_{\alpha}$ states are real, the number of nonzero observables drops from $80$ to $44$, and for each graph the PPT/NPT character changes only at a single analytic threshold in $\alpha$. This allowed us to generate $1.5\times10^{6}$ exactly labeled states at the graph level and to evaluate the models on graphs which were unseen during training.

On the held-out test set, the full 44-feature MLP ensemble achieves an accuracy of $95.73\%$ and a ROC--AUC of $0.9927$. Reducing the number of observables has only a modest impact on performance with the MI-36 subset achieving an accuracy of $94.87\%$, just $0.86$ percentage points below the full model, while the SHAP-32 subset reaches $93.42\%$, a decrease of $2.32$ percentage points. Most classification errors occur for states with weak negativity, particularly those close to the PPT boundary. We also observe that the mean predicted NPT probability increases steadily with negativity, even though negativity was not used as a training target.

The two selection methods rank the observables very differently. The eight diagonal-generator observables have an estimated MI of zero with the label but occupy the eight highest SHAP positions. They determine the diagonal of the density matrix, which for $A_{\alpha}$ states is the normalized degree sequence of the graph and does not depend on $\alpha$. A model trained only on them is at chance level within mixed-region graphs (ROC--AUC $0.50$), yet it classifies $78.83\%$ of the states from PPT-only graphs as PPT, so these features carry graph-level rather than state-level information. The remaining 36 observables determine the off-diagonal entries of $\rho_{\alpha}$ and are informationally complete for this family, which is consistent with the small loss of the MI-36 model.

The comparison at $32$ features suggests that these graph-dependent observables may matter when they are combined with the others. SHAP selects observables by how the trained network uses them and not by their marginal relevance to the label, and the SHAP-selected subset outperforms the MI-selected one ($93.42\%$ against $87.21\%$). The two subsets differ in a revealing way. SHAP-32 retains the eight diagonal-generator observables and discards twelve mixed diagonal--off-diagonal correlations, whereas MI-32 discards the diagonal-generator observables together with four mixed correlations. Relative to the full model, MI-32 loses $8.52$ percentage points, while SHAP-32 loses only $2.32$ points. The diagonal-generator observables, although uninformative on their own within a graph, may therefore improve classification when part of the off-diagonal set is missing. Once all $36$ off-diagonal observables are present, adding the diagonal-generator observables improves accuracy by only $0.86$ points. A possible explanation is the dependence of the diagonal on the off-diagonal entries for $A_{\alpha}$ states, which may allow the diagonal observables to partly compensate for omitted correlations. However, this explanation has not been tested directly. We also note that the SHAP-32 set omits twelve off-diagonal correlations and therefore does not determine $\rho_{\alpha}$ completely, so the classifier operates in a regime where direct reconstruction of the state from the measured values is not possible.

As an independent diagnostic, we evaluated the trained models on $100{,}000$ PPT-entangled states certified by the enhanced CCNR criterion. No such states are present in the training data, and none was used for training or model selection. To test whether the response on these states is simply a consequence of their proximity to the PPT boundary, we compared them with two sets of $100{,}000$ certified-separable states covering the same range of minimum partial-transpose eigenvalue. These controls follow from two sufficient conditions for $A_{\alpha}$ states that we derived: $\alpha\ge1/2$ for graphs without cross edges, and $\alpha\ge\alpha_{\mathrm{cert}}$ for graphs with cross edges. All three classifiers assign more than $99.98\%$ of the PPT-entangled states to the NPT class, although these states are PPT, while most of the separable controls at the same eigenvalues are assigned to the PPT class (Table~\ref{tab:ppt_entangled_eval}). The fraction of the cross-edge control assigned to the NPT class ranges from $0.02\%$ for MI-36 to $13.94\%$ for the full model. The MI-36 model, which excludes the diagonal-generator observables, is nearly perfect on the cross-edge control, whereas SHAP-32 is better on the no-cross-edge control only. The models therefore show a clear tendency to assign PPT-entangled states to the entangled class, and this tendency is not explained by proximity to the PPT boundary alone. One possible interpretation is that the models capture structure associated with entanglement beyond the PPT/NPT labels on which they were trained, but the present results do not conclusively establish this.

Several limitations apply to this work. The separability conditions are sufficient but not necessary, so the controls represent two families of separable states and not all of them, and since they were generated differently from the PPT-entangled states, differences other than entanglement cannot be excluded. States generated from the same graph are correlated, so the reported rates are descriptive. The residual NPT assignments on the separable controls, in particular on the no-cross-edge control, show that the response is not exact. SHAP-32 and MI-32 differ in which off-diagonal observables they keep as well as in whether the diagonal-generator observables are present, so their comparison shows that the SHAP-selected set is better but does not isolate the diagonal observables as the cause. We have not established why the diagonal-generator observables affect the behavior on the separable controls, and the contrast between MI-36 and SHAP-32 on the two controls remains unexplained.

Within these limits, the results show that for $A_{\alpha}$-graph states family, a small set of expectation values, $36$ or in some settings $32$, generalized Bloch observables retain most of the predictive performance of the full 44-observable representation. The reduced observable sets are of practical interest because they lower the number of expectation values that must be estimated compared with full tomography~\cite{thew2002}. Such classifiers may become more valuable in higher dimensions such as $4\otimes4$ and $5\otimes5$, where tomography is far more expensive~\cite{erhard2020}, but this lies outside the present work. Natural extensions include other state families and dimensions, training with entanglement-aware labels, robustness to finite-sample noise in the expectation values, a closer study of the response on PPT-entangled states, and a comparison of measurement settings and not only observable counts. A direct test of the role of the diagonal-generator observables is also needed, for example by ablating or shuffling them in the reduced sets, by adding them to the MI-32 set, and by ablating them on the separable controls.


\begin{thebibliography}{99}

\bibitem{horodecki2009}
R.~Horodecki, P.~Horodecki, M.~Horodecki, and K.~Horodecki,
``Quantum entanglement,''
Rev. Mod. Phys. \textbf{81}, 865--942 (2009).

\bibitem{gurvits2004}
L.~Gurvits,
``Classical complexity and quantum entanglement,''
J. Comput. Syst. Sci. \textbf{69}, 448--484 (2004).

\bibitem{peres1996}
A.~Peres,
``Separability criterion for density matrices,''
Phys. Rev. Lett. \textbf{77}, 1413--1415 (1996).

\bibitem{horodecki1996}
M.~Horodecki, P.~Horodecki, and R.~Horodecki,
``Separability of mixed states: Necessary and sufficient conditions,''
Phys. Lett. A \textbf{223}, 1--8 (1996).

\bibitem{horodecki1997}
P.~Horodecki,
``Separability criterion and inseparable mixed states with positive partial transposition,''
Phys. Lett. A \textbf{232}, 333--339 (1997).

\bibitem{bennett1999}
C.~H. Bennett, D.~P. DiVincenzo, T.~Mor, P.~W. Shor, J.~A. Smolin, and B.~M. Terhal,
``Unextendible product bases and bound entanglement,''
Phys. Rev. Lett. \textbf{82}, 5385--5388 (1999).

\bibitem{horodecki1998}
M.~Horodecki, P.~Horodecki, and R.~Horodecki,
``Mixed-state entanglement and distillation: Is there a ``bound'' entanglement in nature?''
Phys. Rev. Lett. \textbf{80}, 5239--5242 (1998).

\bibitem{guhne2009}
O.~G{\"u}hne and G.~T{\'o}th,
``Entanglement detection,''
Phys. Rep. \textbf{474}, 1--75 (2009).

\bibitem{chenwu2003}
K.~Chen and L.-A. Wu,
``A matrix realignment method for recognizing entanglement,''
Quantum Inf. Comput. \textbf{3}, 193--202 (2003).

\bibitem{rudolph2005}
O.~Rudolph,
``Further results on the cross norm criterion for separability,''
Quantum Inf. Process. \textbf{4}, 219--239 (2005).

\bibitem{zhang2008}
C.-J. Zhang, Y.-S. Zhang, S.~Zhang, and G.-C. Guo,
``Entanglement detection beyond the computable cross-norm or realignment criterion,''
Phys. Rev. A \textbf{77}, 060301(R) (2008).

\bibitem{erhard2020}
M.~Erhard, M.~Krenn, and A.~Zeilinger,
``Advances in high-dimensional quantum entanglement,''
Nat. Rev. Phys. \textbf{2}, 365--381 (2020).

\bibitem{thew2002}
R.~T. Thew, K.~Nemoto, A.~G. White, and W.~J. Munro,
``Qudit quantum-state tomography,''
Phys. Rev. A \textbf{66}, 012303 (2002).

\bibitem{carleo2019}
G.~Carleo, I.~Cirac, K.~Cranmer, L.~Daudet, M.~Schuld,
N.~Tishby, L.~Vogt-Maranto, and L.~Zdeborov{\'a},
``Machine learning and the physical sciences,''
Rev. Mod. Phys. \textbf{91}, 045002 (2019).

\bibitem{gao2018}
J.~Gao, L.-F. Qiao, Z.-Q. Jiao, Y.-C. Ma, C.-Q. Hu, R.-J. Ren,
A.-L. Yang, H.~Tang, M.-H. Yung, and X.-M. Jin,
``Experimental machine learning of quantum states,''
Phys. Rev. Lett. \textbf{120}, 240501 (2018).

\bibitem{roik2021}
J.~Roik, K.~Bartkiewicz, A.~Černoch, and K.~Lemr,
``Accuracy of entanglement detection via artificial neural networks and human-designed entanglement witnesses,''
Phys. Rev. Applied \textbf{15}, 054006 (2021).

\bibitem{ma_yung2018}
Y.-C. Ma and M.-H. Yung,
``Transforming Bell's inequalities into state classifiers with machine learning,''
npj Quantum Inf. \textbf{4}, 34 (2018).

\bibitem{koutny2023}
D.~Koutn{\'y}, L.~Gin{\'e}s, M.~Mocza{\l}a-Dusanowska, S.~H{\"o}fling,
C.~Schneider, A.~Predojevi{\'c}, and M.~Je{\v z}ek,
``Deep learning of quantum entanglement from incomplete measurements,''
Sci. Adv. \textbf{9}, eadd7131 (2023).

\bibitem{asif2023}
N.~Asif, U.~Khalid, A.~Khan, T.~Q. Duong, and H.~Shin,
``Entanglement detection with artificial neural networks,''
Sci. Rep. \textbf{13}, 1562 (2023).

\bibitem{lu2018}
S.~Lu, S.~Huang, K.~Li, J.~Li, J.~Chen, D.~Lu, Z.~Ji, Y.~Shen,
D.~Zhou, \emph{et al.},
``Separability-entanglement classifier via machine learning,''
Phys. Rev. A \textbf{98}, 012315 (2018).

\bibitem{goes2021}
C.~B.~D. Goes, A.~Canabarro, E.~I. Duzzioni, and T.~O. Maciel,
``Automated machine learning can classify bound entangled states with tomograms,''
Quantum Inf. Process. \textbf{20}, 99 (2021).

\bibitem{hiesmayr2021}
B.~C. Hiesmayr,
``Free versus bound entanglement, a NP-hard problem tackled by machine learning,''
Sci. Rep. \textbf{11}, 19739 (2021).

\bibitem{hein2004}
M.~Hein, J.~Eisert, and H.~J. Briegel,
``Multiparty entanglement in graph states,''
Phys. Rev. A \textbf{69}, 062311 (2004).

\bibitem{braunstein2006anncomb}
S.~L. Braunstein, S.~Ghosh, and S.~Severini,
``The Laplacian of a graph as a density matrix: A basic combinatorial approach to separability of mixed states,''
Ann. Comb. \textbf{10}, 291--317 (2006).

\bibitem{wu2006}
C.-W. Wu,
``Conditions for separability in generalized Laplacian matrices and diagonally dominant matrices as density matrices,''
Phys. Lett. A \textbf{351}, 18--22 (2006).

\bibitem{braunstein2006pra}
S.~L. Braunstein, S.~Ghosh, T.~Mansour, S.~Severini, and R.~C. Wilson,
``Some families of density matrices for which separability is easily tested,''
Phys. Rev. A \textbf{73}, 012320 (2006).

\bibitem{hildebrand2008}
R.~Hildebrand, S.~Mancini, and S.~Severini,
``Combinatorial laplacians and positivity under partial transpose,''
Math. Struct. Comput. Sci. \textbf{18}, 205--219 (2008).

\bibitem{kumar2026}
R.~Kumar and S.~Adhikari,
``A tunable framework for quantum states from combinatorial graphs and graph-theoretic entanglement detection,''
Ann. Phys. \textbf{494}, 170681 (2026).

\bibitem{chen_guestrin2016}
T.~Chen and C.~Guestrin,
``XGBoost: A scalable tree boosting system,''
in \emph{Proceedings of the 22nd ACM SIGKDD International Conference
on Knowledge Discovery and Data Mining} (2016), pp. 785--794.

\bibitem{kapoor_narayanan2023}
S.~Kapoor and A.~Narayanan,
``Leakage and the reproducibility crisis in machine-learning-based science,''
Patterns \textbf{4}, 100804 (2023).

\bibitem{lundberg_lee2017}
S.~M. Lundberg and S.-I. Lee,
``A unified approach to interpreting model predictions,''
in \emph{Advances in Neural Information Processing Systems},
Vol.~30 (2017), pp. 4765--4774.

\bibitem{nikiforov2017}
V.~Nikiforov,
``Merging the A- and Q-spectral theories,''
Appl. Anal. Discrete Math. \textbf{11}, 81--107 (2017).

\bibitem{bertlmann2008}
R.~A. Bertlmann and P.~Krammer,
``Bloch vectors for qudits,''
J. Phys. A: Math. Theor. \textbf{41}, 235303 (2008).

\bibitem{vidalwerner2002}
G.~Vidal and R.~F. Werner,
``Computable measure of entanglement,''
Phys. Rev. A \textbf{65}, 032314 (2002).

\bibitem{he2016}
K.~He, X.~Zhang, S.~Ren, and J.~Sun,
``Deep residual learning for image recognition,''
in \emph{Proceedings of the IEEE Conference on Computer Vision and
Pattern Recognition} (2016), pp. 770--778.

\bibitem{hendrycks2016}
D.~Hendrycks and K.~Gimpel,
``Gaussian error linear units (GELUs),''
arXiv:1606.08415 [cs.LG] (2016).

\bibitem{srivastava2014}
N.~Srivastava, G.~Hinton, A.~Krizhevsky, I.~Sutskever, and R.~Salakhutdinov,
``Dropout: A simple way to prevent neural networks from overfitting,''
J. Mach. Learn. Res. \textbf{15}, 1929--1958 (2014).

\bibitem{lakshminarayanan2017}
B.~Lakshminarayanan, A.~Pritzel, and C.~Blundell,
``Simple and scalable predictive uncertainty estimation using deep ensembles,''
in \emph{Advances in Neural Information Processing Systems},
Vol.~30 (2017).

\bibitem{kingma_ba2015}
D.~P. Kingma and J.~Ba,
``Adam: A method for stochastic optimization,''
in \emph{Proceedings of the International Conference on Learning
Representations} (2015).

\bibitem{gal_ghahramani2016}
Y.~Gal and Z.~Ghahramani,
``Dropout as a Bayesian approximation: Representing model uncertainty
in deep learning,''
in \emph{Proceedings of the 33rd International Conference on Machine
Learning}, Proc. Mach. Learn. Res. \textbf{48}, 1050--1059 (2016).

\end{thebibliography}
\end{document}